\documentclass[10pt,journal,letterpaper]{IEEEtran}
\usepackage[T1]{fontenc}
\usepackage[utf8]{inputenc}
\usepackage{amsmath,amssymb,amsthm,bm}
\usepackage{graphicx,booktabs,array,microtype,cite}
\usepackage[hidelinks]{hyperref}
\graphicspath{{figures/}}
\hypersetup{pdftitle={Structured Primal ADMM for Near-Field Channel Estimation and Localization},pdfauthor={Sajad Daei, Gabor Fodor, and Mikael Skoglund}}
\newtheorem{theorem}{Theorem}
\newtheorem{proposition}{Proposition}

\newcounter{algorithm}
\newcommand{\C}{\mathbb C}
\newcommand{\R}{\mathbb R}
\newcommand{\T}{\mathbb T}
\newcommand{\A}{\mathcal A}
\newcommand{\F}{\mathcal F}
\newcommand{\HT}{\mathcal H_{\mathrm T}}
\newcommand{\vct}[1]{\mathbf{#1}}
\newcommand{\norm}[1]{\lVert #1\rVert}

\newcommand{\ip}[2]{\langle #1,#2\rangle}
\newcommand{\fr}{\mathrm{Fr}}
\newcommand{\nf}{\mathrm{sph}}
\newcommand{\ja}{\mathrm{JA}}
\newcommand{\eps}{\varepsilon}

\usepackage{color}

\DeclareMathOperator{\Tr}{Tr}
\DeclareMathOperator{\diag}{diag}
\DeclareMathOperator{\vecop}{vec}
\DeclareMathOperator{\rank}{rank}
\DeclareMathOperator{\Rea}{Re}
\DeclareMathOperator*{\argmin}{arg\,min}
\title{Structured Primal ADMM for Near-Field Channel Estimation and Localization}
\author{Sajad~Daei,~\IEEEmembership{Senior Member,~IEEE,}
G\'{a}bor~Fodor,~\IEEEmembership{Fellow,~IEEE,}
and Mikael~Skoglund,~\IEEEmembership{Fellow,~IEEE}%
\thanks{S. Daei and M. Skoglund are with KTH Royal Institute of Technology, Stockholm, Sweden. G. Fodor is with KTH Royal Institute of Technology and Ericsson Research, Stockholm, Sweden (e-mail: sajado@kth.se; gaborf@kth.se; skoglund@kth.se). This work was supported in part by Digital Futures and the EU Horizon projects MULTIPLY-6G and QUEST-6G under Project IDs 101293106 and 101292676, respectively. G. Fodor was also supported by SSF grant FUS21-0004 SAICOM.}%
\thanks{A preliminary version of this work was presented at EUSIPCO 2026~\cite{daei2026curvature}.}%
}
\begin{document}
\maketitle
\begin{abstract}
Wavefront curvature allows large-aperture receivers to distinguish
propagation paths not only by their directions but also by their
distances, opening new possibilities for near-field channel
estimation and spatial localization. Exploiting this information
with limited pilot observations requires an estimator that
preserves the continuous angular structure while remaining
computationally tractable. This paper develops a range-indexed
atomic-norm framework and a structured primal alternating
direction method of multipliers (ADMM) that exploits the
underlying moment formulation without relying on general-purpose
semidefinite solvers. We establish convergence of the primal
ADMM and show that its measurement multiplier directly yields
dual polynomials for range-angle localization. Explicit
approximation bounds and computable primal-dual certificates
provide a means of assessing reconstruction accuracy, while
a coefficient-domain implementation with continuous atom
insertion accommodates larger harmonic models. Unlike
angular-first chirp-rate methods, the proposed representation
preserves distinct range components even when propagation
paths share the same bearing. Numerical experiments demonstrate
accurate near-field localization and improved channel estimation
over the tested chirp-rate baseline, particularly with limited
hybrid-pilot observations and closely spaced or identical
path bearings in the evaluated scenarios. These findings
establish a computational foundation for exploiting wavefront
curvature in near-field channel acquisition, range-selective
beam focusing, and integrated sensing and communications.
\end{abstract}
\begin{IEEEkeywords}
Atomic norm minimization, alternating direction method or multipliers (ADMM), channel estimation, integrated sensing and communications, near-field communications.
\end{IEEEkeywords}

\section{Introduction}
The aperture of a wireless receiver is becoming a source of spatial information as well as array gain. An electrically large array observes wavefront curvature that carries distance as well as direction. For near-field integrated sensing and communication (ISAC), this connects channel acquisition and spatial localization: pilot observations support range-selective beam focusing and can help locate users and reflectors, even when collected through limited radio-frequency (RF) chains~\cite{lu2014massive,alkhateeb2014hybrid,liu2023tutorial}.

The first obstacle is deciding which propagation detail can be discarded. A plane-wave model removes the range-dependent phase needed for spatial ranging. Our work \emph{When Near Becomes Far}~\cite{daei2025boundary} showed that this simplification must be judged against the task, the mismatch metric, and its tolerance. Estimation inherits the same limitation: solving an approximate model more accurately does not remove propagation error. A small channel residual therefore need not imply accurate physical coordinates.

Retaining curvature creates a computational obstacle. Polar dictionaries describe near-field channels~\cite{cui2022polar}, but refining both range and angle grids increases storage and coherence; angular grids also introduce basis mismatch~\cite{chi2011mismatch}. These issues are consequential in ISAC because channel estimation and localization demand different accuracy checks~\cite{wang2023isac}. Our earlier near-field ISAC work~\cite{daei2025isac} studied spatial phase nonlinearity through lifting. \emph{Convexity Meets Curvature}~\cite{daei2026curvature} then encoded range dependence in Bessel coefficient maps and preserved continuous angles with Vandermonde atoms. That convex representation motivates the solver developed here.

The difficulty is not merely replacing a general semidefinite solver. Several range-dependent moment blocks share one pilot-measurement constraint, and the associated multiplier must retain its physical scaling for localization. We exploit this structure through primal ADMM, building on atomic-norm and moment methods for continuous sparse estimation~\cite{tang2013offgrid,candes2014sr,bhaskar2013denoising,boyd2011admm,bayat2020separating}. Approximation error and numerical error are accounted for separately.

An alternative strategy estimates angular modes before recovering ranges from their waveforms. The discrete chirp-rate (DCR) method of~\cite{xi2026dcr} follows this route and then refines coordinates with a spherical-wave model. Its native approach requires a path count and waveform recovery. Equal-bearing paths admit one merged angular mode, although their ranges remain encoded in the combined waveform; nearby bearings can make waveform inversion poorly conditioned.

We instead retain separate range-indexed atoms in joint estimation and obtain continuous-angle localization functions from the ADMM measurement multiplier. Neither the convex program nor its dual polynomials require the path count, i.e. the number of sources. Our continuous inverse-range work~\cite{daei2026living} considers the complementary fully continuous range-angle problem. Here we develop and verify a computationally explicit estimator with continuous angles and prescribed range bins.

\subsection{Contributions and Relation to Prior Work}

Building on the harmonic factorization and atomic formulation
in~\cite{daei2026curvature}, we make the following contributions.

\begin{enumerate}

\item \emph{Structured primal ADMM and dual localization:}
We develop a structured primal ADMM that estimates the near-field
channel from pilot measurements. Its measurement multiplier directly
yields dual polynomials whose peaks identify candidate bearings in
each range bin.
We derive an exact moment formulation for the finite-harmonic estimator
in which a common measurement constraint links range-indexed Toeplitz
blocks. Our balanced primal ADMM uses a cached singular value
decomposition for the shared measurement update and projects the range
blocks independently. We establish convergence under the stated
assumptions.

\item \emph{Modeling-error bounds and numerical certification:}
We use model-error bounds to set the fidelity radius for the pilot
measurements. We also certify how close a feasible reconstruction's
objective value is to the optimum.
Given a bound on the total path-gain magnitude, we translate
the applicable bounds for Fresnel approximation, harmonic truncation,
and inverse-range discretization into allowances that augment the noise
radius. We bracket the finite-harmonic optimum using a feasible primal
reconstruction and a dual certificate verified over the angular
continuum. The same bracket bounds the coefficient mass that the
reconstruction assigns to regions with a verified dual margin.

\item \emph{Coefficient-domain ADMM with continuous atom insertion:}
For larger harmonic models, we replace dense semidefinite projections
with coefficient updates on an active set of atoms. A dual search
identifies violations that guide the insertion of new atoms at
continuous angles in the prescribed range bins. Feasible objective
bounds assess the resulting reconstruction against the full
continuous-angle estimation problem.

\item \emph{Range separation at equal and nearby bearings:}
Our range-indexed formulation preserves distinct atoms for paths
that share a bearing and occupy different range bins. The dual
readout can therefore select separate range candidates at the
shared bearing. In angular-first DCR estimation, equal-bearing paths
admit a shared angular mode, and the native readout assigns a chirp
rate to each mode. We derive a necessary observation-count condition
for its waveform inversion matrix to have full column rank and show
how nearby bearings can make the inversion ill-conditioned.

\end{enumerate}

In noiseless direct-array experiments, the moment solver
produced tight feasible objective brackets and accurate path
coordinates after fixed-bin refinement. In the reported hybrid-pilot
comparisons on Fresnel channels with path ranges on the prescribed
grid, the coefficient-domain estimator achieved lower channel
normalized mean-square error (NMSE) before path extraction than the
tested DCR baseline. In noisy equal-bearing scenes with the path count
given to both readouts, our method recovered both paths within the
prescribed angle and range tolerances more often than DCR did.

\emph{Outline:}
Section~\ref{sec:model} introduces the system model. Sections~\ref{sec:atomic} and~\ref{sec:admm} develop the estimator and its ADMM implementations. Section~\ref{sec:dual} gives dual and numerical checks, Section~\ref{sec:comparison} analyzes the DCR comparison, and Section~\ref{sec:results} presents the experiments. Proofs are given in the appendices.

\emph{Notation:} Inner products are conjugate-linear in the first argument: $\ip{\vct u}{\vct v}=\vct u^H\vct v$ and $\ip{\vct U}{\vct V}_F=\Tr(\vct U^H\vct V)$. Convex duality uses their real parts; $\mathrm i^2=-1$. We write $\T=\R/(2\pi\mathbb Z)$, $[K]=\{1,\ldots,K\}$, and $\vct e_i$ for the $i$th canonical basis vector in the indicated space. The space $\HT$ consists of Hermitian Toeplitz matrices, $\mathbb B_2$ is the Euclidean unit ball, and $\Pi_{\mathcal C}$ denotes Euclidean projection. The operators $\vecop$ and $\dagger$ denote column stacking and the Moore-Penrose pseudoinverse; $[a]_+=\max\{a,0\}$. Matrix rows and columns start at one; sensor indices start at zero. The observation and harmonic dimensions are $J$ and $M$, respectively. The Bessel function of the first kind and order $p$
is denoted by $\mathrm{J}_p$.

\section{System Model}

\label{sec:model}
\subsection{A Narrowband Channel for Communication and Sensing}
\begin{figure}[t]
    \centering
    \includegraphics[scale=0.45]{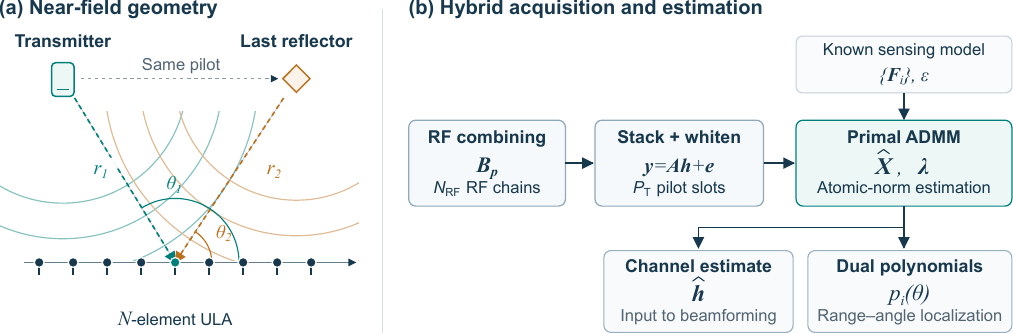}
    \caption{Near-field ISAC with a centered ULA. (a) Curved wavefronts from two paths in one pilot-separated channel; coordinates use the midpoint. (b) RF combining, stacking, and whitening produce $\vct y=\vct A\vct h+\vct e$. ADMM yields a channel estimate and dual polynomials for continuous-angle localization on prescribed range bins.}
\label{fig:system}
    
\end{figure}

Consider the receiver in Fig.~\ref{fig:system}, with a uniform linear array (ULA) of $N$ sensors and spacing $d>0$. Its sensor coordinates are
\begin{equation}
 x_n=(n-n_0)d,\quad n=0,\ldots,N-1,
 \label{eq:coords}
\end{equation}
where $n_0=0$ or $(N-1)/2$ selects the first sensor or midpoint. For propagation speed $c_0$ and carrier $f_c$, define $\lambda=\frac{c_0}{f_c}$, $k_0=\frac{2\pi}{\lambda}$, and aperture $D=(N-1)d$. Let $r\in[r_{\min},r_{\max}]$, $0<r_{\min}\le r_{\max}<\infty$, and $\theta\in\Theta=[0,\pi]$. A source or last reflector at $(r,\theta)$ has
\begin{align}
 R_n(r,\theta)&=\sqrt{r^2-2rx_n\cos\theta+x_n^2},\label{eq:distance}\\
 a_{\nf}(r,\theta)[n]&=e^{-\mathrm i k_0(R_n(r,\theta)-r)}.\label{eq:spherical}
\end{align}
Angles use the positive array axis; broadside is $\frac{\pi}{2}$. Stacking gives $\vct a_{\nf}(r,\theta)\in\C^N$. Common phase and attenuation enter a complex gain. The phase-only aperture model excludes sensor-dependent amplitudes, calibration errors, and mutual coupling.

For one pilot-separated user or sensing component, the channel has $L$ paths:
\begin{equation}
 \vct h=\sum_{\ell=1}^{L}c_\ell\vct a(r_\ell,\theta_\ell).
 \label{eq:channel}
\end{equation}
Here $c_\ell\ne0$ is the complex path gain.
The response $\vct a$ denotes the spherical-wave,
Fresnel, or finite-harmonic approximation, as
specified by the corresponding model or experiment.
The proposed estimator uses the finite-harmonic response.
Coordinates locate the transmitter or last reflector relative to the receiver. Range comes from spatial curvature, not round-trip delay. The channel stays static across $P_T$ slots at one carrier, with $N_{\mathrm{RF}}$ RF chains and changing combiners.

In slot $p\in\{1,\ldots,P_T\}$, a combiner $\vct B_p\in\C^{N_{\mathrm{RF}}\times N}$, typically with $|[\vct B_p]_{j,n+1}|=N^{-1/2}$, produces a known-pilot observation \cite{daei2026curvature,cui2022polar}. After pilot normalization and stacking,
\begin{equation}
 \vct y_0=\vct B\vct h+\vct n_0,\quad
 \vct B=[\vct B_1^T\ \cdots\ \vct B_{P_T}^T]^T.
 \label{eq:hybrid}
\end{equation}
Assuming equal normalized pilot energies and
independent circularly symmetric complex Gaussian
receiver noise with variance $\sigma^2$ per sensor
sample and slot, $\vct n_0\sim\mathcal{CN}(0,\sigma^2\vct C_B)$, where $\vct C_B=\operatorname{blkdiag}(\vct B_1\vct B_1^H,\ldots,\vct B_{P_T}\vct B_{P_T}^H)$. Let $J=\rank(\vct C_B)$ and choose a whitening matrix $\vct L\in\C^{J\times P_TN_{\mathrm{RF}}}$ from its nonzero eigenspace so that $\vct L\vct C_B\vct L^H=\vct I_J$. Then
\begin{equation}
 \begin{aligned}
 \vct y&=\vct A\vct h+\vct e,\\
 \vct A&=\vct L\vct B\in\C^{J\times N},
 \end{aligned}
 \label{eq:whitened}
\end{equation}
where $\vct y=\vct L\vct y_0$ and $\vct e=\vct L\vct n_0\sim\mathcal{CN}(0,\sigma^2\vct I_J)$. For failure probability $\delta\in(0,1)$, use
\begin{equation}
 \eps_{\mathrm n}
 =\sigma\sqrt{J+\sqrt{2J\log(1/\delta)}+\log(1/\delta)}.
 \label{eq:noise}
\end{equation}
Then $\norm{\vct e}_2\le\eps_{\mathrm n}$ with probability at least $1-\delta$. Direct sampling has $P_T=1$, $\vct B_1=\vct L=\vct I_N$, and $\vct A=\vct I_N$.

\subsection{Fresnel Curvature and Approximation Error}
The second-order path expansion gives\cite{daei2025isac,daei2026mathematical}:
\begin{equation}
 a_{\fr}(r,\theta)[n]=\exp\!\left(\mathrm i k_0x_n\cos\theta-
 \mathrm i\frac{k_0x_n^2}{2r}\sin^2\theta\right).
 \label{eq:fresnel}
\end{equation}
Range enters through the quadratic phase. In the far-field limit it disappears, leaving the angular response $e^{\mathrm i k_0x_n\cos\theta}$. Thus the planar narrowband model cannot separate same-bearing paths by range.

Let $x_{\max}=\max_n|x_n|$ and $\zeta=x_{\max}/r_{\min}<1$. Appendix~\ref{app:paraxial} establishes
\begin{align}
 \max_{n,r,\theta}|a_{\nf}-a_{\fr}|&\le\Delta_{\mathrm{par}},\label{eq:parbound}\\
 \Delta_{\mathrm{par}}&=\min\!\left\{2,\frac{k_0(1+\zeta)x_{\max}^3}{2(1-\zeta)^5r_{\min}^2}\right\}.\nonumber
\end{align}
Note that increasing harmonic order cannot remove Fresnel mismatch.
All ranges, angles, and gains are defined relative to the chosen array reference. Changing from the first sensor to the midpoint requires transforming the coordinates and common phase. For~\eqref{eq:spherical}, the gains satisfy $c_c=c_f e^{-\mathrm i k_0(r_c-r_f)}$, where subscripts $f$ and $c$ denote the first-sensor and centered references. Re-expanding the Fresnel response at the new reference introduces a new approximation. Keeping the same numerical $(r,\theta,c)$ after shifting the origin generally changes the scene.

\subsection{Range Discretization}
Let $\mathcal R=\{r_1,\ldots,r_K\}\subseteq[r_{\min},r_{\max}]$ be a prescribed grid of $K\ge1$ distinct ranges. Angles remain continuous in $\Theta$. If $\mu=1/r$ and $\mu_i=1/r_i$,
\begin{equation}
 \norm{\vct a_{\fr}(r,\theta)-\vct a_{\fr}(r_i,\theta)}_2
 \le\frac{k_0}{2}|\mu-\mu_i|\left(\sum_nx_n^4\right)^{1/2}.
 \label{eq:griderror}
\end{equation}
Inverse range, rather than range itself, therefore controls this uniform discretization bound.

Define $h_\mu=\sup_{\mu\in[1/r_{\max},1/r_{\min}]}\min_i|\mu-\mu_i|$. For $K\ge2$ nodes containing both endpoints of $[r_{\min},r_{\max}]$, the smallest inverse-range fill distance is
\begin{equation}
 h_\mu^\star=\frac{1/r_{\min}-1/r_{\max}}{2(K-1)},
 \label{eq:inversegrid}
\end{equation}
achieved by uniform inverse-range spacing. The proofs of
\eqref{eq:griderror} and~\eqref{eq:inversegrid} are provided
in Appendix~\ref{app:approx}. Numerical experiments use
logarithmically spaced range nodes, with source ranges selected
from this set and angles estimated continuously. For arbitrary
source ranges,~\eqref{eq:griderror} characterizes the
corresponding discretization error.

\section{Finite-Harmonic Atomic Estimation}
\label{sec:atomic}
\subsection{A Range-Indexed Harmonic Operator}
With the range bins fixed, we now express the response in each bin
as a finite sum of angular harmonics. This gives a common angular
representation across bins and allows us to bound the truncation
error in the pilot measurements. Set $z_n=k_0x_n$ and $\xi_{n,i}=\frac{k_0x_n^2}{4r_i}$. The Jacobi-Anger (JA) identities~\cite{dlmf}, with $\mathrm{J}_j(\cdot)$ denoting the Bessel function of the first kind of order $j$, give
\begin{equation}
 \begin{split}
 a_{\fr}(r_i,\theta)[n]&=e^{-\mathrm i\xi_{n,i}}\sum_{p,q\in\mathbb Z}
 \mathrm i^{p+q}\mathrm{J}_p(z_n)\mathrm{J}_q(\xi_{n,i}) e^{\mathrm i(p+2q)\theta}.
 \end{split}\label{eq:bessel}
\end{equation}
Choose nonnegative integer orders $P$ and $Q$, retain $|p|\le P$ and $|q|\le Q$, set $I=P+2Q$ and $M=2I+1$, and aggregate repeated harmonics:
\begin{align}
 C_{n,i,m}&=e^{-\mathrm i\xi_{n,i}}\sum_{\substack{|p|\le P,\ |q|\le Q\\p+2q=m}}
 \mathrm i^{p+q}\mathrm{J}_p(z_n)\mathrm{J}_q(\xi_{n,i}),\label{eq:coeff}\\
 \vct v_I(\theta)&=(e^{\mathrm i m\theta})_{m=-I}^I,\qquad
 \vct D_i=(C_{n,i,m})_{n,m}.\label{eq:vand}
\end{align}
The truncated atom is $\vct a_{\ja}(r_i,\theta)=\vct D_i\vct v_I(\theta)$. We use unnormalized harmonic vectors and store each range block as a column. Signed $x_n$ must be retained in the linear Bessel argument for centered arrays; only the tail bounds use $|z_n|$.

Aggregation reduces $(2P+1)(2Q+1)$ terms to $M$ harmonics without further approximation~\cite{daei2026curvature}. For $X\ge0$, an integer $s\ge0$, and $a>0$, define
\begin{equation}
 E_s(X;a)=\frac{2e^{X\sinh a-(s+1)a}}{1-e^{-a}}.
 \label{eq:tail}
\end{equation}

\begin{proposition}
\label{prop:tail}
Let $a_1,a_2>0$, $E_P=E_P(k_0x_{\max};a_1)$, and $E_Q=E_Q(\frac{k_0x_{\max}^2}{4r_{\min}};a_2)$. The truncated Fresnel atom satisfies
\begin{equation}
 \max_{n,i,\theta}|a_{\fr}-a_{\ja}|
 \le\Delta_{\ja}:=E_P+E_Q+E_PE_Q.
 \label{eq:deltaja}
\end{equation}
For a fixed aperture and range interval, $\Delta_{\ja}\to0$ as $P,Q\to\infty$.
\end{proposition}
Proof: see Appendix~\ref{app:approx}.

For real $z$ and integers $H\ge s\ge0$ with $H+2>|z|/2$, define
\begin{equation}
 b_s(z)=2\sum_{j=s+1}^{H}|\mathrm{J}_j(z)|+
 \frac{2(|z|/2)^{H+1}}{(H+1)!\,[1-|z|/(2H+4)]}.
 \label{eq:computedtail}
\end{equation}
This bounds the two-sided Bessel tail. Set
\begin{align*}
 \delta_{n,i}&=b_P(z_n)+b_Q(\xi_{n,i})+b_P(z_n)b_Q(\xi_{n,i}),\\
 \Delta_{\ja}^{\mathrm{sens}}&=\max_{n,i}\delta_{n,i}.
\end{align*}
The product expansion gives $\max_{n,i,\theta}|a_{\fr}-a_{\ja}|\le\Delta_{\ja}^{\mathrm{sens}}$. The bound tends to zero as $P,Q\to\infty$. For a known coefficient budget $\sum_\ell|c_\ell|\le C_{\max}$, the observation allowance is
\begin{equation}
 \eps_{\ja}=\norm{\vct A}_2C_{\max}
 \max_i\left(\sum_n\delta_{n,i}^2\right)^{1/2}.
 \label{eq:tailradius}
\end{equation}
Appendix~\ref{app:approx} proves these bounds. Their numerical evaluations use ordinary floating-point arithmetic.

Assign path $\ell$ to a closest inverse-range node,
$i_\ell\in\argmin_{i\in[K]}|r_\ell^{-1}-r_i^{-1}|$, breaking ties arbitrarily. For on-grid truth, $r_\ell=r_{i_\ell}$; otherwise this assignment incurs the range error in~\eqref{eq:griderror}. Let $\vct F_i=\vct A\vct D_i\in\C^{J\times M}$ and $\vct F=[\vct F_1\ \cdots\ \vct F_K]\in\C^{J\times KM}$. The corresponding lifted scene is
\begin{equation}
 \begin{aligned}
 \vct X&=[\vct x_1\ \cdots\ \vct x_K]\in\C^{M\times K},\\
 \vct x_i&=\sum_{\ell:i_\ell=i}c_\ell\vct v_I(\theta_\ell),
 \end{aligned}
 \label{eq:lift}
\end{equation}
and the finite measurement operator is
\begin{equation}
 \F(\vct X)=\vct F\vecop(\vct X),\qquad
 \vct y=\F(\vct X)+\vct e_{\mathrm{tot}}.
 \label{eq:forward}
\end{equation}
Set $C_x=(k_0/2)(\sum_nx_n^4)^{1/2}$. A sufficient physical-data radius is
\begin{equation}
 \eps\ge\eps_{\mathrm n}+\eps_{\ja}+\norm{\vct A}_2C_{\max}
 \left[\sqrt N\Delta_{\mathrm{par}}+C_xh_\mu\right].
 \label{eq:radius}
\end{equation}
The total error $\vct e_{\mathrm{tot}}$ includes noise and the applicable approximation terms. Matched JA data incur no JA mismatch; Fresnel data incur no spherical mismatch. The channel estimate is $\widehat{\vct h}=\sum_i\vct D_i\widehat{\vct x}_i$, with $\vct A\widehat{\vct h}=\F(\widehat{\vct X})$. Using~\eqref{eq:radius} requires an externally specified bound $C_{\max}$ on the total path-gain magnitude.

\subsection{An Exact Moment Primal}
Define $\A=\{\vct v_I(\theta)\vct e_i^T:i\in[K],\theta\in\T\}$, where $\vct e_i\in\R^K$, and allow arbitrary complex coefficients. The atomic norm is
\begin{equation}
 \norm{\vct X}_{\A}=\inf\left\{\sum_\ell|c_\ell|:
 \vct X=\sum_\ell c_\ell\vct v_I(\theta_\ell)\vct e_{i_\ell}^T\right\}.
 \label{eq:atomicnorm}
\end{equation}
Because different range atoms occupy different columns, this norm is the sum of $K$ one-dimensional moment norms. We solve
\begin{equation}
 \min_{\vct X}\norm{\vct X}_{\A}\quad\text{s.t.}\quad
 \norm{\F(\vct X)-\vct y}_2\le\eps.
 \tag{P}\label{eq:primal}
\end{equation}
Let $v_\star$ denote the optimal value of~\eqref{eq:primal}.
The full-circle domain permits an exact Toeplitz
representation. It introduces no additional measurement
atoms because the truncated Fresnel response satisfies
\[
 \vct D_i\vct v_I(-\theta)
 =\vct D_i\vct v_I(\theta).
\]
Thus every full-circle angle can be folded into $[0,\pi]$
without changing its measurement atom or coefficient cost.
Consequently, the measurement-domain optimization has the
same optimal value on these two domains. A narrower angular
sector requires additional localizing constraints.

\begin{theorem}
\label{thm:sdp}
Problem~\eqref{eq:primal} is equivalent to
\begin{align}
 \min_{\{\vct T_i,\vct x_i,t_i\}}\quad
 &\sum_{i=1}^{K}\left(\frac{\Tr\vct T_i}{2M}+\frac{t_i}{2}\right)\nonumber\\
 \text{s.t.}\quad &\vct T_i\in\HT,\quad
 \begin{bmatrix}\vct T_i&\vct x_i\\\vct x_i^H&t_i\end{bmatrix}\succeq0,
 \quad i\in[K],\label{eq:sdp}\\
 &\norm{\vct F\vecop(\vct X)-\vct y}_2\le\eps.\nonumber
\end{align}
\end{theorem}
Proof: see Appendix~\ref{app:primal-proofs}.

The $K$ cones couple only through $J$ complex measurements. This is the structure exploited by the following primal algorithm.

\section{A Structured Primal ADMM}
\label{sec:admm}
\subsection{Balancing Without Changing the Estimator}
Introduce
\begin{equation}
 \widetilde{\vct T}_i=\vct T_i/M,\quad
 \widetilde{\vct x}_i=\vct x_i/\sqrt M,\quad
 \vct G=\sqrt M\,\vct F.
 \label{eq:balance}
\end{equation}
The physical cone is a congruence of
$\vct S_i=\left[\begin{smallmatrix}\widetilde{\vct T}_i&\widetilde{\vct x}_i\\\widetilde{\vct x}_i^H&t_i\end{smallmatrix}\right]$,
whose cost is $(\Tr\widetilde{\vct T}_i+t_i)/2$. Balancing is therefore exact. It does not renormalize physical atoms or their gains.

Introduce copies $\vct Z_i\succeq0$ and a residual $\vct r$ in the radius-$\eps$ Euclidean ball, with
\begin{equation}
 \vct S_i=\vct Z_i,\qquad
 \vct G\widetilde{\vct x}+\vct r=\vct y,
 \label{eq:split}
\end{equation}
where $\widetilde{\vct X}=[\widetilde{\vct x}_1\ \cdots\ \widetilde{\vct x}_K]$ and $\widetilde{\vct x}=\vecop(\widetilde{\vct X})$. There are \emph{two blocks}: all moment variables form the first; $(\{\vct Z_i\},\vct r)$ form the second. Independent projections within a block are not additional Gauss-Seidel ADMM blocks.

With penalty $\beta>0$, a fixed metric $w>0$, and scaled multipliers $(\vct U_i,\vct s)$, the nonconstant augmented objective is
\begin{align}
 &\frac12\sum_i(\Tr\widetilde{\vct T}_i+t_i)
 +\frac{\beta}{2}\sum_i\norm{\vct S_i-\vct Z_i+\vct U_i}_F^2\nonumber\\
 &\hspace{5mm}+\frac{\beta w}{2}
 \norm{\vct G\widetilde{\vct x}+\vct r-\vct y+\vct s}_2^2,
 \label{eq:lagrangian}
\end{align}
with the Toeplitz, positive-semidefinite (PSD), and ball indicator functions understood. The parameter $w$ weights an equality residual; it is not a regularization parameter and does not replace $\eps$.

\subsection{Closed-Form Moment and Measurement Updates}
At iteration $k$, let
$\vct H_i=\vct Z_i^k-\vct U_i^k$ and define
$\vct q=\vecop([\vct q_1\ \cdots\ \vct q_K])$,
where $\vct q_i=\vct H_i[1:M,M+1]\in\C^M$. The first block is updated by
\begin{align}
 \widetilde{\vct T}_i^{k+1}
 &=\Pi_{\HT}(\vct H_i[1\!:\!M,1\!:\!M])-\frac{\vct I_M}{2\beta},\label{eq:Tupdate}\\
 t_i^{k+1}&=\Rea H_i[M+1,M+1]-\frac{1}{2\beta},\label{eq:tupdate}\\
 (2\vct I+w\vct G^H\vct G)\widetilde{\vct x}^{k+1}
 &=2\vct q+w\vct G^H(\vct y-\vct r^k-\vct s^k).
 \label{eq:xnormal}
\end{align}
The factor $2$ in~\eqref{eq:xnormal} accounts for the two off-diagonal blocks in the Hermitian Frobenius norm.

For $\Pi_{\HT}$, first Hermitian-symmetrize the input $\vct H$. Average its lower diagonals:
\begin{equation}
 \tau_j=\frac{1}{M-j}\sum_{n=1}^{M-j}H[n+j,n],\quad 0\le j<M.
 \label{eq:toeplitzavg}
\end{equation}
The projection has first column $\bm\tau=(\tau_0,\ldots,\tau_{M-1})^T$, with $\tau_0\in\R$, and first row $\bm\tau^H$.

A direct solve of~\eqref{eq:xnormal} involves $KM$ complex variables. Instead set $\vct b=\vct y-\vct r^k-\vct s^k$ and apply Woodbury's identity:
\begin{equation}
 \widetilde{\vct x}^{k+1}=\vct q+
 \vct G^H(\vct G\vct G^H+2w^{-1}\vct I_J)^{-1}(\vct b-\vct G\vct q).
 \label{eq:woodbury}
\end{equation}
Cache a compact SVD
$\vct G=\vct U\vct\Sigma\vct V^H$, where
$\vct U\in\C^{J\times r_G}$,
$\vct V\in\C^{KM\times r_G}$,
$r_G=\rank(\vct G)$, and
$\vct\Sigma=\diag(\sigma_1,\ldots,\sigma_{r_G})$
contains the positive singular values. Define
\begin{equation}
 \vct K_w=\vct V\diag\!\left(\frac{\sigma_j}{2/w+\sigma_j^2}\right)\vct U^H.
 \label{eq:svdfilter}
\end{equation}
Then~\eqref{eq:woodbury} is $\widetilde{\vct x}^{k+1}=\vct q+\vct K_w(\vct b-\vct G\vct q)$. No inverse of $\vct G^H\vct G$ is formed, and the filter is unchanged when $\beta$ changes.

\begin{proposition}
\label{prop:measurement-correction}
For $w>0$, the matrix $\vct K_w$ in~\eqref{eq:svdfilter} satisfies
\begin{equation}
 \norm{\vct K_w}_2\le\sqrt{w/8}.
 \label{eq:filterbound}
\end{equation}
\end{proposition}
See Appendix~\ref{app:primal-proofs}.

The bound holds for rank-deficient sensing matrices and depends on the metric weight $w$.

\subsection{Cone, Residual, and Multiplier Updates}
The second block consists of independent projections:
\begin{align}
 \vct Z_i^{k+1}&=\Pi_{\succeq0}(\vct S_i^{k+1}+\vct U_i^k),\label{eq:Zupdate}\\
 \vct r^{k+1}&=\Pi_{\eps\mathbb B_2}(\vct y-\vct G\widetilde{\vct x}^{k+1}-\vct s^k),\label{eq:rupdate}\\
 \vct U_i^{k+1}&=\vct U_i^k+\vct S_i^{k+1}-\vct Z_i^{k+1},\label{eq:Uupdate}\\
 \vct s^{k+1}&=\vct s^k+\vct G\widetilde{\vct x}^{k+1}+\vct r^{k+1}-\vct y.
 \label{eq:supdate}
\end{align}
PSD projection Hermitian-symmetrizes its input and clips negative eigenvalues to zero. Ball projection multiplies a nonzero vector $\vct z$ by $\min\{1,\eps/\norm{\vct z}_2\}$; the zero-vector case is handled directly.

\begin{center}
\fbox{\begin{minipage}{0.93\columnwidth}
\refstepcounter{algorithm}\label{alg:admm}
\textbf{Algorithm \thealgorithm: Fresnel atomic-norm ADMM}
\begin{enumerate}
\item Build the aggregated $\vct D_i$, $\vct F$, and $\vct G$; cache~\eqref{eq:svdfilter}. Initialize copies and multipliers.
\item Update Toeplitz moments, scalars, and harmonic vectors using~\eqref{eq:Tupdate}-\eqref{eq:xnormal} and~\eqref{eq:svdfilter}.
\item Project onto the $K$ PSD cones and the residual ball using~\eqref{eq:Zupdate}-\eqref{eq:rupdate}.
\item Update the multipliers using~\eqref{eq:Uupdate}-\eqref{eq:supdate}. Recover $\vct X=\sqrt M\widetilde{\vct X}$ and~\eqref{eq:lambdamap}.
\item Check splitting residuals, physical feasibility, dual boundedness, and an objective bound or gap estimate. Repeat until all prescribed tests pass.
\item Extract candidate paths from the raw dual polynomials. Refit gains; if needed, apply the separately labelled fixed-bin angular correction.
\end{enumerate}
\end{minipage}}
\end{center}

\subsection{Convergence and Computational Cost}
\begin{theorem}
\label{thm:convergence}
Suppose~\eqref{eq:sdp} admits a primal-dual saddle point and all ADMM updates are exact. Let $w>0$ be fixed and let $\beta>0$ be constant after finitely many initial iterations, with the unscaled multipliers preserved whenever $\beta$ changes. Then the splitting residuals vanish, the moment objective converges to the optimum of~\eqref{eq:primal}, the unscaled multipliers converge to a dual optimum, and the primal iterates converge to a primal optimum.
\end{theorem}
Proof: see Appendix~\ref{app:primal-proofs}.

For Algorithm~\ref{alg:admm}, the theorem establishes that the harmonic
estimate converges to a solution of~\eqref{eq:primal} and that the
measurement multiplier used to form the range-indexed dual polynomials
for path extraction converges to a dual optimizer.
At a finite stopping iteration, a feasible objective bracket bounds
optimization error, and Section~\ref{sec:results} evaluates estimation
quality through channel NMSE and bearing and range errors.

When $\beta$ changes to $\beta'$, rescale $\vct U_i\leftarrow(\beta/\beta')\vct U_i$ and $\vct s\leftarrow(\beta/\beta')\vct s$, keeping $w$ fixed. The convergence result requires the exact PSD projection.

For $J\le KM$, the SVD setup costs $O(J^2KM)$. Each iteration uses $O(JKM)$ work for the measurement correction, $O(KM^2)$ for Toeplitz averaging, and $O(K(M+1)^3)$ for dense cone projections. Storage is $O(JKM+KM^2)$, excluding saved histories. The $K$ PSD projections can be parallelized. ADMM avoids a coupled interior-point system per iteration; it retains a cubic dense-eigenvalue cost in the harmonic dimension.

\subsection{Coefficient ADMM with Continuous Atom Insertion}
\label{sec:coefficient}
For larger harmonic dimensions, we use a finite set $\mathcal S=\{(i_s,\vartheta_s)\}_{s=1}^{S}$ and the measurement dictionary $\vct D_{\mathcal S}=[\vct F_{i_s}\vct v_I(\vartheta_s)]_{s=1}^{S}$. For $\bm\alpha\in\C^S$, the restricted problem is $\min_{\bm\alpha}\norm{\bm\alpha}_1$ subject to $\bm\alpha\in\mathcal C_{\mathcal S}:=\{\bm\alpha:\norm{\vct D_{\mathcal S}\bm\alpha-\vct y}_2\le\eps\}$. Splitting $\bm\alpha=\bm\zeta$ gives
\begin{align}
 \bm\alpha^{k+1}&=\Pi_{\mathcal C_{\mathcal S}}(\bm\zeta^k-\vct u_{\mathrm a}^k),\nonumber\\
 \bm\zeta^{k+1}&=\operatorname{soft}_{1/\beta}(\bm\alpha^{k+1}+\vct u_{\mathrm a}^k),\label{eq:coefficient-admm}\\
 \vct u_{\mathrm a}^{k+1}&=\vct u_{\mathrm a}^k+\bm\alpha^{k+1}-\bm\zeta^{k+1}.\nonumber
\end{align}
Here $\operatorname{soft}_{t}(z)=z[1-t/|z|]_+$ is applied entrywise, with value zero at $z=0$. Let
\[
 d_{\mathcal S}=\norm{(\vct I_J-\vct D_{\mathcal S}\vct D_{\mathcal S}^{\dagger})\vct y}_2.
\]
The restricted problem is feasible if and only if $\eps\ge d_{\mathcal S}$. For $\eps>d_{\mathcal S}$, a cached SVD and a scalar root solve compute the projection and a finite measurement multiplier. The feasible zero-radius case is handled as an affine equality constraint. At the positive-radius boundary $\eps=d_{\mathcal S}>0$, the projection still exists, but a finite residual-ball multiplier need not exist. The multiplier construction below assumes strict feasibility or a feasible zero-radius constraint.

Let $\vct a=\bm\zeta^k-\vct u_{\mathrm a}^k$, and let
$\bm\gamma^{k+1}$ denote the measurement multiplier of the
projection subproblem, using the equality
$\vct y-\vct D_{\mathcal S}\bm\alpha-\vct r=0$ with
$\norm{\vct r}_2\le\eps$. Its stationarity condition is
\[
 \bm\alpha^{k+1}-\vct a
 =\vct D_{\mathcal S}^H\bm\gamma^{k+1}.
\]
The corresponding measurement-domain dual variable is
$\bm\lambda^{k+1}=\beta\bm\gamma^{k+1}$. This map is derived in Appendix~\ref{app:dual-proofs}.

For a fixed feasible atom set, these iterations solve the
restricted coefficient problem. Continuous atom insertion
enlarges that set whenever the dual search finds a violating
atom. Theorem~\ref{thm:convergence} applies to moment ADMM;
it does not establish convergence of a finite atom-insertion
schedule. We assess the coefficient implementation through
its feasible atomic reconstruction and continuum dual lower
bound. Direct-array tests use moment ADMM, whereas hybrid
experiments use coefficient ADMM with atom insertion.

\section{Dual Polynomials and Numerical Verification}
\label{sec:dual}
\subsection{Measurement-Domain Dual Variable and Continuum Bounds}
All objective and dual bounds in this section refer to the
finite-harmonic problem~\eqref{eq:primal}. Its dual variable
is paired with the measured vector $\vct y$; balancing does
not change this measurement-domain variable. Propagation
and truncation errors are accounted for separately through
the fidelity radius. The dual problem is
\begin{equation}
 \max_{\bm\lambda}\ \Rea(\vct y^H\bm\lambda)-\eps\norm{\bm\lambda}_2
 \quad\text{s.t.}\quad\max_{i\in[K],\,\theta\in\T}|p_i(\theta)|\le1,
 \tag{D}\label{eq:dual}
\end{equation}
where
\begin{equation}
 p_i(\theta)=\vct v_I(\theta)^H\vct F_i^H\bm\lambda.
 \label{eq:poly}
\end{equation}
\begin{proposition}
\label{prop:multiplier-map}
For the moment splitting~\eqref{eq:split}, the physical measurement dual variable is
\begin{equation}
 \bm\lambda^k=-\beta w\,\vct s^k.
 \label{eq:lambdamap}
\end{equation}
Under Theorem~\ref{thm:convergence}, it converges to an optimizer of~\eqref{eq:dual}.
\end{proposition}
The proof is in Appendix~\ref{app:dual-proofs}. The coefficient algorithm instead uses $\bm\lambda^{k+1}=\beta\bm\gamma^{k+1}$. Nonunique dual optima need not give identical vectors; compare their objectives, feasibility, and contacts. At primal-dual optimality, every norm-attaining atomic decomposition of a primal optimum satisfies
\begin{equation}
 p_{i_\ell}(\theta_\ell)=c_\ell/|c_\ell|,\qquad c_\ell\ne0.
 \label{eq:contact}
\end{equation}
Contact is necessary, but additional off-support control and injectivity are needed for unique recovery.

A sampled maximum cannot establish continuum feasibility. For $p(\theta)=\sum_{m=-I}^{I}d_m e^{-\mathrm i m\theta}$, set $A_j=\sum_m|m|^j|d_m|$ for $j=1,2$, and $A_0=\sum_m|d_m|$. With $Q_g$ equispaced nodes, $h=\pi/Q_g$, and sampled maximum $b_g$, one valid enclosure is
\begin{equation}
 \sup_{\theta\in\T}|p(\theta)|\le\sqrt{b_g^2+h^2(A_1^2+A_0A_2)}.
 \label{eq:enclosure}
\end{equation}
A coefficient-independent alternative is the following.
\begin{proposition}
\label{prop:dual-enclosure}
Let $p$ be a trigonometric polynomial of degree at most $I$, $h=\pi/Q_g$, and $b_g=\max_{0\le q<Q_g}|p(2\pi q/Q_g)|$, with integer $Q_g\ge1$. If $I^2h^2<2$, then
\begin{equation}
 \sup_{\theta\in\T}|p(\theta)|\le\frac{b_g}{1-I^2h^2/2}.
 \label{eq:bernstein-enclosure}
\end{equation}
\end{proposition}
Appendix~\ref{app:dual-proofs} proves both enclosures. Fast Fourier transform (FFT) evaluation supplies $b_g$; refinement tightens the bound. The moment implementation also permits semidefinite Gram bounds.

\subsection{Feasible Objective Bounds}
For a valid continuum upper bound $b$ on all $|p_i|$, set
\begin{align}
 \bm\lambda_{\mathrm f}&=\frac{\bm\lambda}{\max\{1,b\}},\nonumber\\
 d_{\mathrm{lb}}&=\Rea(\vct y^H\bm\lambda_{\mathrm f})-
 \eps\norm{\bm\lambda_{\mathrm f}}_2.
 \label{eq:lower}
\end{align}
This gives a dual lower bound. Raw polynomials are not rescaled in plots.

A moment objective is an upper bound only for a primal-feasible iterate. If $\vct X$ satisfies the data constraint,
project each $\vct T_i$ onto $\HT$ and form
$\vct B_i=
\left[\begin{smallmatrix}
\vct T_i & \vct x_i\\
\vct x_i^H & t_i
\end{smallmatrix}\right]$. Then set
\begin{equation}
 \delta_i=[-\lambda_{\min}(\vct B_i)]_+,\quad
 (\vct T_i,t_i)\leftarrow(\vct T_i+\delta_i\vct I_M,t_i+\delta_i).
 \label{eq:repair}
\end{equation}
The repaired block is PSD, remains Toeplitz, and leaves measurements unchanged. Its objective increases by exactly $\delta_i$. Cone repair alone cannot fix a violated data ball.

A reconstruction using finitely many continuous-angle atoms on the prescribed range grid and satisfying
\begin{equation}
 \norm{\sum_\ell\widehat c_\ell\vct F_{i_\ell}\vct v_I(\widehat\theta_\ell)-\vct y}_2\le\eps
 \label{eq:sparseupper}
\end{equation}
gives $d_{\mathrm{lb}}\le v_\star\le U:=\sum_\ell|\widehat c_\ell|$. Appendix~\ref{app:feasible-proofs} proves this bound. We report $g_{\mathrm{rel}}=(U-d_{\mathrm{lb}})/\max\{1,U,|d_{\mathrm{lb}}|\}$. An infeasible moment objective gives only a gap estimate. If numerical feasibility uses $\eps+\tau$ with $\tau\ge0$, both bounds must use that same radius. For a candidate finite support
$S\subseteq[K]\times\T$, define
$\vct W_S=
[\vct F_i\vct v_I(\theta)]_{(i,\theta)\in S}$. For any $\bm\lambda_S$ satisfying $\norm{\vct W_S^H\bm\lambda_S}_\infty\le1$, weak duality gives
\begin{equation}
 \begin{split}
 \ell_S&:=\Rea(\vct y^H\bm\lambda_S)-\eps\norm{\bm\lambda_S}_2\le v_S,\\
 v_S&:=\min_{\vct b}\{\norm{\vct b}_1:\norm{\vct W_S\vct b-\vct y}_2\le\eps\}.
 \end{split}\label{eq:supportbound}
\end{equation}
A feasible atomic upper bound below $\ell_S$ excludes that support. A cost below the generating coefficient sum alone excludes only the original gains. Appendix~\ref{app:feasible-proofs} proves~\eqref{eq:supportbound}.

An objective bracket also controls reconstructed mass. Write a finite complex measure on $[K]\times\T$ as $\widehat\nu=(\widehat\nu_i)_{i=1}^{K}$. Its total-variation measure is $|\widehat\nu|(E)=\sum_i|\widehat\nu_i|(E_i)$, where $E_i=\{\theta:(i,\theta)\in E\}$, and its total-variation norm is $\norm{\widehat\nu}_{\mathrm{TV}}=|\widehat\nu|([K]\times\T)$. The measurement operator is $\F_\nu\widehat\nu=\sum_i\int\vct F_i\vct v_I(\theta)\,d\widehat\nu_i(\theta)$.
\begin{proposition}
\label{prop:dual-margin}
Let $\widehat\nu$ be data feasible with $\norm{\widehat\nu}_{\mathrm{TV}}\le U$, and let $\bm\lambda_{\mathrm f}$ be dual feasible. If its polynomials satisfy $|p_i(\theta)|\le1-\gamma$ on a measurable set $E\subseteq[K]\times\T$, where $\gamma>0$, then
\begin{equation}
 |\widehat\nu|(E)\le(U-d_{\mathrm{lb}})/\gamma.
 \label{eq:leakage}
\end{equation}
\end{proposition}
Proof: see Appendix~\ref{app:dual-proofs}.

The bound limits the coefficient mass that a feasible reconstruction
can assign to the set $E$, where the dual-polynomial magnitude stays
at least $\gamma$ below one. Proximity to unknown true paths additionally requires nondegeneracy or identifiability. A gap estimate cannot replace $U-d_{\mathrm{lb}}$.

\subsection{Path Extraction and Fixed-Bin Correction}
Candidate angles are local maxima of $|p_i(\theta)|$ on $[0,\pi]$. For $\vct d_i=\vct F_i^H\bm\lambda$, analytic peak refinement uses
\begin{equation}
 p_i^{(j)}(\theta)=\sum_{m=-I}^{I}(-\mathrm i m)^j d_{i,m}e^{-\mathrm i m\theta}.
 \label{eq:polyderiv}
\end{equation}
Candidate peaks are ranked by their polynomial magnitudes.
After selecting a peak, nearby candidates in the same range
bin are suppressed. Peaks at the same angle in different
range bins remain eligible, allowing equal-bearing paths to
be selected separately. The experiments retain $L=2$ peaks;
unknown path count is not evaluated.

For selected bins and $\bm\theta=(\theta_1,\ldots,\theta_L)^T$, form $\vct W(\bm\theta)=[\vct F_{i_\ell}\vct v_I(\theta_\ell)]_{\ell=1}^{L}$ and refit $\widehat{\vct c}=\vct W^\dagger\vct y$. If the sparse fit remains outside the ball, locally minimize
\begin{equation}
 \phi(\bm\theta)=\tfrac12\norm{\vct W(\bm\theta)\vct W(\bm\theta)^\dagger\vct y-\vct y}_2^2.
 \label{eq:vp}
\end{equation}
This variable-projection correction~\cite{golub1973vp} changes only angles and gains. For full-column-rank $\vct W$, let $\vct z=\vct W\widehat{\vct c}-\vct y$ and $\vct w'_\ell=\vct F_{i_\ell}(\mathrm i m e^{\mathrm i m\theta_\ell})_m$. The exact residual Jacobian is
\begin{equation}
 \partial_{\theta_\ell}\vct z=(\vct I-\vct W\vct W^\dagger)\vct w'_\ell\widehat c_\ell
 -(\vct W^\dagger)^H\vct e_\ell(\vct w'_\ell)^H\vct z.
 \label{eq:vprojJac}
\end{equation}
Stack real and imaginary parts for a small real least-squares correction with backtracking. This is local postprocessing, not a second globally convergent convex estimator. Continuously moving the ranges further relaxes the original prior and is labelled separately.

\subsection{Numerical Acceptance}
Monitor splitting residuals, the unweighted data fit, and physical PSD/Toeplitz feasibility after undoing~\eqref{eq:balance}; Appendix~\ref{app:primal-proofs} specifies the residual operators. The ball copy is feasible after projection, while the physical data residual need not be. A feasible objective bracket certifies near-optimality independently of splitting convergence. A stopping policy can impose additional tests, but neither splitting convergence nor an objective bracket establishes coordinate accuracy. The extracted sparse fit is checked separately from the convex-channel fit.

\section{Comparison with Sequential Angle-Range Estimation}
\label{sec:comparison}
\subsection{Matched DCR Formulation}
\label{sec:caseBdcr}
The proposed readout searches for angular peaks separately in each
range bin. To understand why this matters when paths share a bearing,
we compare it with a sequential readout that first estimates angular
modes and then recovers range from the waveform associated with each
mode. The CVX/SDPT3~\cite{cvx} reference is a matched constrained adaptation of~\cite{xi2026dcr}; it solves a different atomic norm from~\eqref{eq:primal}. With $\bar n=n-n_0$,
\begin{equation}
 f=\frac{d\cos\theta}{\lambda},\quad
 \varphi=\frac{d^2\sin^2\theta}{2\lambda r},\quad
 g_\varphi[n]=e^{-2\pi\mathrm i\varphi\bar n^2}.
 \label{eq:dcradapt}
\end{equation}
Let $\vct g_\varphi=(g_\varphi[n])_{n=0}^{N-1}$ and $\varphi_{\max}=d^2/(2\lambda r_{\min})$. An orthonormal principal component analysis (PCA) basis $\vct G_{\mathrm{DCR}}\in\C^{N\times P_{\mathrm{DCR}}}$, trained on $1000$ chirps over $[0,\varphi_{\max}]$, is assessed by a continuum projection bound
\begin{equation}
 \delta_{\mathrm{DCR}}\ge
 \sup_{0\le\varphi\le\varphi_{\max}}
 \frac{\norm{(\vct I_N-\vct G_{\mathrm{DCR}}\vct G_{\mathrm{DCR}}^H)\vct g_\varphi}_2}{\sqrt N}.
 \label{eq:dcrprojection}
\end{equation}
Its contribution to the observation radius is
\begin{equation}
 \eps_{\mathrm{DCR}}=\norm{\vct A}_2C_{\max}\sqrt N\,\delta_{\mathrm{DCR}}.
 \label{eq:dcrradius}
\end{equation}

This allowance uses a bound over the full chirp-rate interval, including points between the training samples.

\subsection{Equal- and Nearby-Bearing Paths}
\label{sec:dcrstructure}
\label{sec:equalbearing}
The DCR lift $\vct X_{\mathrm{DCR}}\in\C^{P_{\mathrm{DCR}}\times N}$ uses the basis $\vct G_{\mathrm{DCR}}$ defined in Section~\ref{sec:caseBdcr}. Its approximated channel is $h_{\mathrm{DCR}}[n]=\sum_{j=1}^{P_{\mathrm{DCR}}}[\vct G_{\mathrm{DCR}}]_{n+1,j}[\vct X_{\mathrm{DCR}}]_{j,n+1}$, where
\begin{equation}
 \begin{aligned}
 \vct X_{\mathrm{DCR}}&=\sum_{\ell=1}^{L}\vct u_\ell\vct a_{\mathrm{ang}}(f_\ell)^T,\\
 \vct u_\ell&=c_\ell e^{-2\pi\mathrm i f_\ell n_0}\vct G_{\mathrm{DCR}}^H\vct g_{\varphi_\ell},
 \end{aligned}
 \label{eq:dcrlift}
\end{equation}
where $\vct a_{\mathrm{ang}}(f)=(e^{2\pi\mathrm i fn})_{n=0}^{N-1}$ and $f_\ell,\varphi_\ell$ follow~\eqref{eq:dcradapt}. The DCR atomic norm, denoted by $\norm{\cdot}_{\mathrm{DCR}}$, charges $\norm{\vct u}_2$ for each atom $\vct u\vct a_{\mathrm{ang}}(f)^T$.
\begin{proposition}
\label{prop:dcrcollapse}
If $\theta_1=\theta_2$ and $r_1\ne r_2$, the two-path lift~\eqref{eq:dcrlift} satisfies
\begin{equation}
 \begin{split}
 \vct X_{\mathrm{DCR}}&=(\vct u_1+\vct u_2)\vct a_{\mathrm{ang}}(f_1)^T,\\
 \norm{\vct X_{\mathrm{DCR}}}_{\mathrm{DCR}}
 &\le\norm{\vct u_1+\vct u_2}_2
 \le\norm{\vct u_1}_2+\norm{\vct u_2}_2.
 \end{split}
 \label{eq:dcrmerge}
\end{equation}
This representation admits an angular moment matrix of rank at most one.
\end{proposition}
See Appendix~\ref{app:dcr-proof}.

The ranges remain encoded in the combined waveform $\vct G_{\mathrm{DCR}}(\vct u_1+\vct u_2)$. A native readout assigning one chirp rate to each angular mode cannot separate the two ranges from that merged mode. In the range-indexed lift~\eqref{eq:lift}, paths in different bins occupy different columns of $\vct X$, and~\eqref{eq:atomicnorm} charges them separately.

Define $\vct V_{\mathrm{DCR}}=[\vct A\diag(\vct a_{\mathrm{ang}}(f_\ell))\vct G_{\mathrm{DCR}}]_{\ell=1}^{L}$. The native waveform readout solves a system with this $J\times LP_{\mathrm{DCR}}$ matrix.
\begin{proposition}
\label{prop:dcr-conditioning}
Full-column-rank waveform recovery requires $J\ge LP_{\mathrm{DCR}}$. For $L=2$, $J\ge2P_{\mathrm{DCR}}$, and $\delta_f=\min_{k\in\mathbb Z}|f_1-f_2-k|$,
\begin{equation}
 \sigma_{\min}(\vct V_{\mathrm{DCR}})\le
 \sqrt2\pi(N-1)\norm{\vct A}_2\norm{\vct G_{\mathrm{DCR}}}_2\delta_f.
 \label{eq:dcr-conditioning}
\end{equation}
\end{proposition}
The proof is in Appendix~\ref{app:dcr-proof}. Thus angular coalescence can impair range readout before the physical Fresnel atoms become identical. This bound identifies a conditioning mechanism, not inevitable failure for every small nonzero gap. Reducing $P_{\mathrm{DCR}}$ changes both the rank requirement and the subspace error.

The parameter-extraction procedure in~\cite{xi2026dcr} takes the path count $L$ as an input and extracts $L$ angular modes. Its principal-logarithm readout needs correct phase branching; adjacent chirp phases outside $(-\pi,\pi)$ require unwrapping. Since range scales as $1/\varphi$, chirp-rate errors can amplify far-range errors. The proposed dual-peak readout uses polynomial evaluation and peak refinement, without waveform inversion or phase-ratio logarithms. Both tested readouts use known $L=2$; neither convex program needs it.

\section{Numerical Results and Communication Implications}
\label{sec:results}
\subsection{Configurations and Metrics}
We first use noiseless direct-array measurements to assess how tightly
the computed primal and dual bounds bracket the optimal objective
value and how accurately the dual peaks identify the path coordinates. We then use hybrid pilots
to evaluate coefficient ADMM with continuous atom insertion. These
experiments measure channel error before path extraction and assess
bearing and range recovery separately.
Let $\vct h_{\mathrm{gen}}$ denote the noiseless array channel
used to generate the observations, and let
$\widehat{\vct h}$ denote the channel returned by the
estimator before path extraction. For trial $t$, define
\(
 q_t=
 \frac{\norm{\widehat{\vct h}_t-\vct h_{\mathrm{gen},t}}_2^2}
      {\norm{\vct h_{\mathrm{gen},t}}_2^2}.
\)
The plotted normalized mean-square error (NMSE) is
$10\log_{10}(T^{-1}\sum_{t=1}^{T}q_t)$ for $T$ trials.
Thus averaging is performed before conversion to decibels.
Channel errors after path extraction and gain refitting are
reported separately.
For the continuous-parameter reference, define
$\bm\eta=
[\bm\theta^T,\bm r^T,
\Rea(\vct c)^T,\operatorname{Im}(\vct c)^T]^T
\in\R^{4L}$,
where $\bm\theta$, $\bm r$, and $\vct c$
collect the path angles, ranges, and complex gains,
respectively. Let
$\vct H_{\bm\eta}=\partial\vct h/\partial\bm\eta$.
Under the whitened Gaussian-noise model, the Fisher
information matrix is
\(
 \vct{\mathcal I}_{\bm\eta}
 =\frac{2}{\sigma^2}
 \Rea\!\left(
 \vct H_{\bm\eta}^H\vct A^H\vct A\vct H_{\bm\eta}
 \right).
\)
When this matrix is nonsingular, the normalized channel
Cram\'er-Rao bound (CRB) is
\(
 C_h=
 \frac{\Rea\Tr\!\left(
 \vct H_{\bm\eta}
 \vct{\mathcal I}_{\bm\eta}^{-1}
 \vct H_{\bm\eta}^H\right)}
 {\norm{\vct h}_2^2}.
\)
The plotted reference averages $C_h$ across trials before
conversion to decibels. It treats ranges as continuous and
does not impose the estimator's finite range grid; it is
therefore a local reference for unbiased estimation, not
a lower bound on the biased grid-based estimator.

Table~\ref{tab:settings} summarizes the two direct-array cases.
Case A tests numerical accuracy with an ill-conditioned measurement
operator and data generated by the same finite-harmonic model used
by the estimator. Case B tests the solver on Fresnel-generated data.
\begin{table}[!t]
\caption{Direct-array configurations. Both cases have $\vct A=\vct I_N$, $K=8$, $L=2$, no added noise, and true angles $(54^\circ,135^\circ)$.}
\label{tab:settings}
\centering\footnotesize\setlength{\tabcolsep}{3pt}
\begin{tabular}{@{}lcc@{}}\toprule
Parameter & Case A & Case B\\\midrule
Reference & First sensor & Midpoint\\
Carrier (GHz) & $0.999308$ & $10$\\
$N$; wavelength (m) & $16$; $0.3$ & $33$; $0.03$\\
Spacing; aperture (m) & $0.0310352$; $0.465528$ & $0.015$; $0.48$\\
Range interval (m) & $[0.709203,14.1841]$ & $[1,15]$\\
True ranges (m) & $(1.66914,6.02668)$ & $(2.16783,6.91935)$\\
Range grid & Logarithmic & Logarithmic\\
Observations & Finite JA & Fresnel\\
$(P,Q)$; $M$ & $(23,9)$; $83$ & $(72,12)$; $193$\\
PSD blocks & $8\times(84\times84)$ & $8\times(194\times194)$\\
Fidelity radius $\eps$ & $6.24036\!\times\!10^{-8}$ & $9.01278\!\times\!10^{-7}$\\
$\operatorname{cond}(\vct F)$ & $3.46\times10^{10}$ & $2.80$\\\bottomrule
\end{tabular}
\end{table}
For the full-row-rank measurement matrices considered,
$\operatorname{cond}(\vct F)$ denotes the spectral
condition number
$\sigma_{\max}(\vct F)/\sigma_{\min}(\vct F)$.
Case A uses matched JA data; its JA/Fresnel discrepancy of $8.26\times10^{-8}$ exceeds $\eps$, so its numerical accuracy is assessed against the matched JA model. Case B uses Fresnel data, $C_{\max}=3$, and JA/DCR allowances of $8.35\times10^{-7}$ and $9.01\times10^{-7}$. The path gains are approximately $c_1=-1.0015-0.3434\mathrm i$ and $c_2=1.1502+0.1330\mathrm i$. Both cases use $w=10^4$ and penalty adaptation from $1$ to $0.5$. Both use logarithmic range grids, which do not minimize the inverse-range fill distance.

\subsection{Convergence and Dual Localization}
\begin{figure*}[!t]
\centering\includegraphics[width=\textwidth]{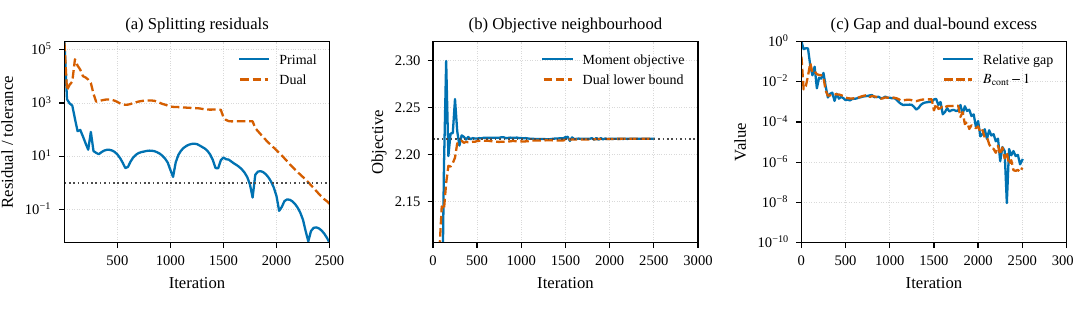}
\caption{Centered moment ADMM: $N=33$, $K=8$, $M=193$, Fresnel data. (a) Residual/tolerance ratios. (b) Moment objective and dual lower-bound calculation near the final objective; dots mark the true gain sum. Early indefinite moment values are not upper bounds. (c) Relative gap estimate and continuum-bound excess. $B_{\rm cont}$ denotes a computed upper bound on
$\max_{i\in[K]}\sup_{\theta\in\T}|p_i(\theta)|$.}
\label{fig:convergence}
\end{figure*}
The centered-array run in Fig.~\ref{fig:convergence} uses the rounded gains above and reaches iteration $2500$. Its final normalized primal and dual residuals are $5.54\times10^{-3}$ and $0.163$, both below one. The gap estimate is $1.31\times10^{-6}$, and the continuum dual bound is $1.000000537$.

The separate reference runs for Cases A and B terminate at $6400$ and $2500$ iterations. Their convex-channel residuals are $1.96\times10^{-8}$ and $9.01\times10^{-7}$, with matched-model channel NMSEs $-170.06$ and $-140.04$~dB. These values describe noiseless numerical accuracy. Case A ends with primal/dual residuals $6.32\times10^{-6}$ and $1.56\times10^{-6}$ below their limits; the raw continuum bounds are $1.00000796$ (A) and $1.00000050$ (B).

\begin{figure*}[!t]
\centering\includegraphics[width=\textwidth]{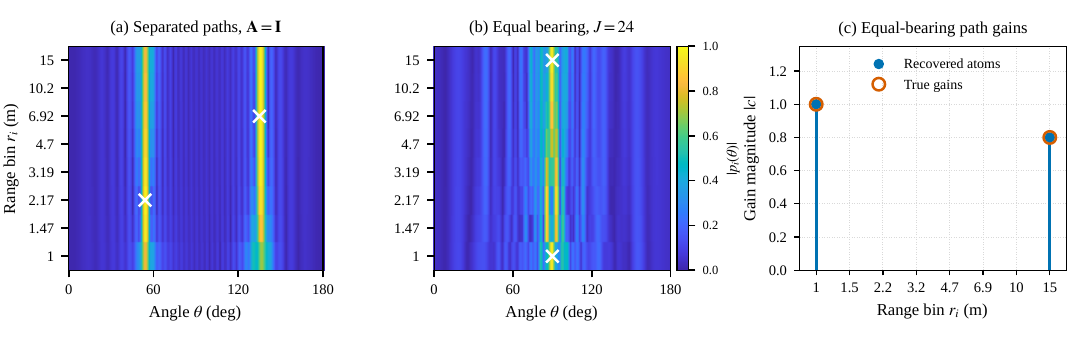}
\caption{Centered dual localization with eight range bins. (a) Direct-array paths at $(54^\circ,2.168\,\mathrm m)$ and $(135^\circ,6.919\,\mathrm m)$. (b) Equal-bearing paths at $90^\circ$, $1$ and $15$~m; $J=24$ hybrid measurements. Crosses mark truth. (c) Recovered gain magnitudes. Rows are discrete bins; colors use $[0,1]$ without polynomial renormalization.}
\label{fig:duals}
\end{figure*}
Fig.~\ref{fig:duals} contrasts angularly separated paths with a noiseless equal-bearing near/far pair of gains $1$ and $0.8e^{\mathrm i\pi/6}$. The equal-bearing reconstruction contains atoms in two
different range bins at the same angle. Its recovered gain magnitudes differ from truth by at most $9.4\times10^{-11}$. The sampled raw maxima in panels (a) and (b) are $1.000000432$ and $1.000000411$; the continuum bounds, rather than the color scale, govern acceptance.

Additional checks on the reference runs verify the multiplier-to-polynomial mapping. Reconstructing the case-A coefficients as $\operatorname{reshape}(\vct F^H\bm\lambda)$ agrees to relative error $2.16\times10^{-13}$; case B satisfies~\eqref{eq:lambdamap} exactly, with cone violation $1.42\times10^{-6}$. Initial two-peak extraction gives correct bins and angular RMS errors $7.35\times10^{-5}$ (A) and $6.46\times10^{-7}$ (B) degrees. However, its gain-refitted residuals $2.07\times10^{-5}$ and $2.22\times10^{-6}$ exceed $\eps$. Fixed-bin correction~\eqref{eq:vp}, without true angles, reduces them to $2.91\times10^{-15}$ and $1.72\times10^{-7}$, with angular errors at floating-point precision (A) and $1.38\times10^{-8}$ degrees (B). The feasible relative objective brackets are $1.81\times10^{-5}$ and $4.82\times10^{-7}$.

\subsection{Effect of the Refinement Model}
In Case B, the constrained DCR baseline uses $P_{\mathrm{DCR}}=8$ and $\delta_{\mathrm{DCR}}=5.23\times10^{-8}$; the maximum adjacent phase is $0.116$ cycles. Its Stage-I RMS errors are $1.2\times10^{-8}$ degrees and $1.5\times10^{-7}$ m. Applying spherical Stage-II refinement to these Fresnel-generated data produces a model discrepancy of $0.297>\eps$ and errors of $0.075^\circ$ and $0.068$ m. Using Fresnel refinement for both methods removes this model inconsistency. The experiment isolates the effect of a refinement model that differs from the data-generating model; performance on spherical-wave data is a separate question.

\subsection{Hybrid-Pilot Protocol and Controls}
\label{sec:hybridsetup}\label{sec:practical}
\begin{table}[!t]
\caption{Hybrid channel-estimation settings. All cases use
four RF chains, eight logarithmic range bins, and
$12$ trials per operating point.}
\label{tab:hybridsettings}
\centering
\footnotesize
\setlength{\tabcolsep}{3pt}
\begin{tabular}{@{}lcccl@{}}
\toprule
Study & $N$ & $J$ & SNR (dB) & Range interval (m)\\
\midrule
SNR sweep   & 16 & 8       & $10$-$40$ & $[0.382,3.375]$\\
Pilot sweep & 33 & $8$-$24$ & 20       & $[1,15]$\\
Angular gap & 33 & 24      & 40         & $[1.1904,15.36]$\\
\bottomrule
\end{tabular}
\end{table}

Table~\ref{tab:hybridsettings} summarizes the three families.
All use $10$~GHz, half-wavelength spacing, four RF chains,
3-bit phases, Fresnel data, and $12$ seeds per point. With full-row-rank slot combiners, $J=4P_T$, so the observation count also specifies the pilot-slot budget.
The two path ranges are drawn from eight known logarithmic
range bins, with gain magnitudes in $[0.5,1]$ and random phases.
Both extraction procedures use $L=2$.

The input SNR is
$10\log_{10}(\norm{\vct h_{\mathrm{gen}}}_2^2/(N\sigma^2))$.
The proposed estimator and automatic-DCR baseline share
observations and radius
$\eps_0=\eps_{\mathrm n}+
\max\{\eps_{\ja},\eps_{\mathrm{DCR}}(P_{\mathrm{auto}})\}$,
with $C_{\max}=2$ and failure probability $0.1$.
Here, $P_{\mathrm{auto}}$ denotes the automatically selected
DCR basis dimension, taking values $6$, $8$, and $7$
in the SNR, pilot-count, and angular-gap experiments,
respectively.
Each manually selected DCR dimension uses its corresponding approximation allowance; the proposed-estimator curve remains unchanged.

These comparisons are conditional on the prescribed range prior. The proposed estimator uses exact membership in the eight range bins, whereas the DCR model represents continuous chirp rates. The results therefore reflect differences in both representation and prior information. Channel NMSE is evaluated before parameter extraction; coordinate recovery is reported separately.

Geometry and gains are paired across sweep points,
with fresh noise. SNR-sweep angles lie in
$[40^\circ,140^\circ]$ with
$|\cos\theta_1-\cos\theta_2|\ge0.5$; pilot-sweep
gaps are at least $10^\circ$. The gap sweep uses bins
$1$ and $4$-$8$, with mean bearing in
$[80^\circ,100^\circ]$. The SNR and gap families were selected using separate
screening seeds and evaluated on fresh reporting draws.
The harmonic dimensions are $M=135$, $211$, and $207$
for the SNR, pilot-count, and angular-gap studies, respectively.

\begin{figure*}[!t]
\centering\includegraphics[width=\textwidth]{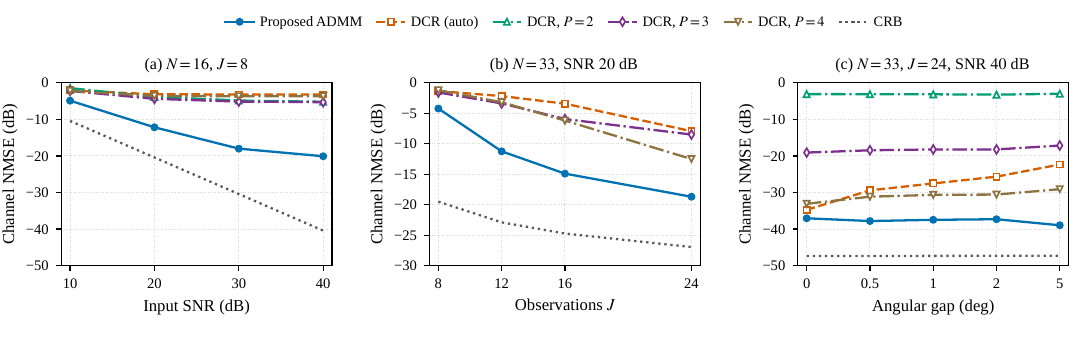}
\caption{Hybrid-pilot channel NMSE, averaged in linear scale over $12$ seeds per point. (a) Input SNR, $N=16$, $J=8$. (b) Observation count, $N=33$, $20$~dB. (c) Angular gap, $N=33$, $J=24$, $40$~dB. Table~\ref{tab:hybridsettings} gives the range priors. Automatic DCR dimensions are $6$, $8$, and $7$, respectively; the other DCR curves use the fixed dimensions shown in the legend. Gap tick positions are equally spaced. The CRB is a continuous two-path local reference.}
\label{fig:channel-results}\label{fig:channel-snr}\label{fig:channel-pilots}\label{fig:channel-gap}\label{fig:practical}
\end{figure*}

\subsection{Channel Estimation under Limited Pilots and
Nearby Bearings}

In Fig.~\ref{fig:channel-snr}(a), the proposed estimator achieves an NMSE of
$-12.17$ versus $-4.39$~dB at $20$~dB input SNR,
and $-20.09$ versus $-5.30$~dB at $40$~dB, relative
to the best tested DCR dimension. The reduction spans
$2.66$-$14.78$~dB.

In Fig.~\ref{fig:channel-pilots}(b), increasing $J$
from $8$ to $24$ improves the proposed estimator's NMSE from
$-4.22$ to $-18.69$~dB; the corresponding DCR values
are $-1.58$ and $-12.51$~dB.

Across the angular gaps in Fig.~\ref{fig:channel-gap}(c),
the proposed estimator's NMSE remains between $-38.96$ and
$-37.05$~dB. Its improvement is $2.30$~dB at equal
bearing and $9.86$~dB at $5^\circ$.
These results demonstrate the channel-estimation performance
of the proposed coefficient-domain implementation under
a fixed computational budget. Channel reconstruction and
path localization are evaluated separately.

\subsection{Coordinate Recovery and Additional Tests}
\label{sec:dcrbetter}
In the $70$-run study, the DCR readout returned a single angular
mode in all $17$ noiseless equal-bearing tests, as predicted by
Proposition~\ref{prop:dcrcollapse} for the merged representation.
In the noisy study, recovery required both matched paths to have a
bearing error of at most $1^\circ$ and a relative range error of at
most $10\%$. We evaluated this criterion separately from numerical
acceptance. For equal-bearing paths, the proposed method recovered
both paths in $18$ of $48$ trials, compared with $4$ of $48$ for DCR.
For ordinary random scenes, the corresponding counts were $15$ and
$23$ out of $48$. The reported DCR counts use truth-assisted
extraction and post-hoc dimension selection. Some trials also
appear in the pilot-count sweep.
\subsection{ADMM Computation and ISAC Implications}
The moment-solver runtimes are $180.55$ s for Case A and $459.71$ s for Case B. In Case A, PSD/residual work accounts for $93.61\%$ of runtime, Toeplitz updates for $4.41\%$, and linear/ball updates for $1.82\%$; SVD setup takes $0.0129$ s. The median solver time for coefficient ADMM was $18.4$~s. These timings describe different models and stopping outcomes, so they do not establish a solver speedup.

The cost of retaining curvature depends on the array geometry. The broadside edge phase $\pi x_{\max}^2/(\lambda r)$ grows with $f_c$ at fixed physical aperture but decreases at fixed $N$ with $d=\lambda/2$. Carrier-frequency comparisons must therefore specify which geometry is held fixed. Harmonic orders track $k_0x_{\max}$ and $k_0x_{\max}^2/(4r_{\min})$, while range-grid refinement reduces the inverse-range fill distance.

For nonzero $\vct h$ and $\widehat{\vct h}$, the fully digital matched-filter combiner $\vct w=\widehat{\vct h}/\norm{\widehat{\vct h}}_2$ and relative error $\delta_h=\norm{\vct h-\widehat{\vct h}}_2/\norm{\vct h}_2$ satisfy
\begin{equation}
 \frac{|\vct h^H\widehat{\vct h}|^2}{\norm{\vct h}_2^2\norm{\widehat{\vct h}}_2^2}
 \ge[1-\delta_h^2]_+.
 \label{eq:beam}
\end{equation}
For transmit symbol power $P_{\mathrm{tx}}$
and spatially white receiver noise with variance
$\sigma^2$, the ideal matched-beam SNR is
$\rho=P_{\mathrm{tx}}\norm{\vct h}_2^2/\sigma^2$.
The corresponding spectral-efficiency loss is at most
\begin{equation}
 \log_2\frac{1+\rho}{1+\rho[1-\delta_h^2]_+}.
 \label{eq:rate}
\end{equation}
Appendix~\ref{app:feasible-proofs} proves this single-user matched-filter combining bound. Under compression, residual-to-channel-error guarantees additionally require injectivity or restricted conditioning of $\vct A$.


\section{Conclusion}
\label{sec:conclusion}
Wavefront curvature provides information that can be exploited
for both near-field channel estimation and spatial localization.
In this paper, we developed a continuous-angle atomic framework
that makes this information accessible through computationally
efficient ADMM algorithms. The proposed primal ADMM exploits
the structure of the moment formulation, while its measurement
multiplier directly yields dual polynomials for range-angle
localization. We also established analytical and numerical
bounds to assess model accuracy and optimization performance,
and developed a coefficient-domain implementation for larger
harmonic models. Numerical results demonstrate improved channel
estimation over the DCR baseline with limited pilot observations,
as well as the ability to distinguish paths sharing the same
bearing. These findings highlight the potential of curvature-aware
atomic estimation for near-field channel acquisition, beam
focusing, and integrated sensing and communications. Future
work will address continuous-range estimation and convergence
guarantees for the atom-insertion implementation.

\appendices
\section{Approximation Bounds}
\label{app:approx}
\label{app:paraxial}
\begin{proof}[Proof of~\eqref{eq:parbound}]
For $u=x_n/r$ and $c=\cos\theta$, define $F(u,c)=\sqrt{1-2uc+u^2}$. Then
\begin{equation}
 F_{uuu}(u,c)=-3(1-c^2)(u-c)(1-2uc+u^2)^{-5/2}.
\end{equation}
If $|u|\le\zeta<1$, the quadratic factor is at least $(1-\zeta)^2$, and $|u-c|\le1+\zeta$. Taylor's theorem yields
\begin{equation}
 |F(u,c)-1+uc-\tfrac12u^2(1-c^2)|
 \le\frac{1+\zeta}{2(1-\zeta)^5}|u|^3.
\end{equation}
Multiply by $r$, bound $|x_n|$ and $r$ uniformly, and use $|e^{\mathrm i v}-1|\le\min\{2,|v|\}$. This proves~\eqref{eq:parbound} for both signed midpoint coordinates and the first-sensor reference.
\end{proof}

\begin{proof}[Proofs of~\eqref{eq:griderror} and~\eqref{eq:inversegrid}]
For $\mu=1/r$ and $\mu_i=1/r_i$, the two Fresnel atoms differ by the phase $-(k_0 x_n^2/2)\sin^2\theta\,(\mu-\mu_i)$. The inequality $|e^{\mathrm i u}-e^{\mathrm i v}|\le|u-v|$ gives
\begin{equation*}
 |a_{\fr}(r,\theta)[n]-a_{\fr}(r_i,\theta)[n]|
 \le\frac{k_0x_n^2}{2}|\mu-\mu_i|.
\end{equation*}
Squaring and summing over $n$ proves~\eqref{eq:griderror}.

With both endpoints included, order the $K$ inverse-range nodes. Their $K-1$ gaps sum to $1/r_{\min}-1/r_{\max}$, so the largest gap is at least the average gap. The fill distance is half the largest gap. Equal gaps attain the lower bound in~\eqref{eq:inversegrid}.
\end{proof}

\begin{proof}[Proof of Proposition~\ref{prop:tail}]
The Bessel generating function on $|t|=e^a$ implies $|\mathrm{J}_j(z)|\le e^{X\sinh a-ja}$ for $j\ge0$, $|z|\le X$. Sum the two tails using $\mathrm{J}_{-j}(z)=(-1)^j\mathrm{J}_j(z)$ to obtain~\eqref{eq:tail}. Each exact exponential factor has modulus one, and its truncated factor has modulus at most one plus its tail. Their product difference gives~\eqref{eq:deltaja}. One possible choice is $a=\operatorname{arcosh}((s+1)/X)$ when $0<X<s+1$, or any positive $a$ otherwise.
\end{proof}

\begin{proof}[Proofs of~\eqref{eq:computedtail} and~\eqref{eq:tailradius}]
Poisson's integral~\cite{dlmf} gives $|\mathrm{J}_j(z)|\le(|z|/2)^j/j!$ for real $z$ and integer $j\ge0$. For $j\ge H+1$, the ratio of successive factorial terms is at most $|z|/(2H+4)<1$. Summing the resulting geometric majorant and retaining the terms up to $H$ gives~\eqref{eq:computedtail}. Applying the product bound used in Proposition~\ref{prop:tail} at each sensor gives $|a_{\fr}(r_i,\theta)[n]-a_{\ja}(r_i,\theta)[n]|\le\delta_{n,i}$. The Euclidean norm, the bound $\sum_\ell|c_\ell|\le C_{\max}$, and the operator norm of $\vct A$ yield~\eqref{eq:tailradius}.
\end{proof}

\begin{proof}[Proof of~\eqref{eq:dcrradius}]
The Fresnel atom factors as $a_{\fr}(r,\theta)[n]=e^{2\pi\mathrm i f\bar n}g_\varphi[n]$. Replacing $\vct g_\varphi$ by $\vct G_{\mathrm{DCR}}\vct G_{\mathrm{DCR}}^H\vct g_\varphi$ changes the atom by a Euclidean error of at most $\sqrt N\delta_{\mathrm{DCR}}$, since the angular modulation is unitary. Summing path errors with $\sum_\ell|c_\ell|\le C_{\max}$ and applying $\vct A$ gives~\eqref{eq:dcrradius}.
\end{proof}

\section{Moment Representation and ADMM}
\label{app:primal-proofs}
\begin{proof}[Proof of Theorem~\ref{thm:sdp}]
For one column, the standard moment representation~\cite{tang2013offgrid,bhaskar2013denoising} applies because the centered vector differs from $(1,e^{\mathrm i\theta},\ldots,e^{\mathrm i(M-1)\theta})^T$ only by a unit scalar. An atomic decomposition gives $\vct T_i=\sum|c_\ell|\vct v_I\vct v_I^H$ and $t_i=\sum|c_\ell|$, attaining its coefficient sum. Conversely, Vandermonde decomposition of a positive Toeplitz matrix and the block-PSD condition yield coefficients with sum at most $\sqrt{(\Tr\vct T_i/M)t_i}$. The arithmetic-geometric mean inequality bounds this by the stated objective. Summing the independent column norms proves equivalence.

It adds no new measurement atoms when the physical domain is $[0,\pi]$: $C_{n,i,-m}=C_{n,i,m}$ implies $\vct D_i\vct v_I(-\theta)=\vct D_i\vct v_I(\theta)$. Angles can thus be folded into the physical half-plane.
\end{proof}

\begin{proof}[Proof of Proposition~\ref{prop:measurement-correction}]
For $s\ge0$, $2/w+s^2\ge2s\sqrt{2/w}$. Thus $s/(2/w+s^2)\le\sqrt{w/8}$, and the result follows from~\eqref{eq:svdfilter}.
\end{proof}

\begin{proof}[Proof of Theorem~\ref{thm:convergence}]
Let $u$ collect all moment variables, $z=(\{\vct Z_i\},\vct r)$, and set
\begin{align*}
 \mathcal Lu&=(\{\vct S_i\},\vct G\widetilde{\vct x}),&\mathcal Mz&=(-\{\vct Z_i\},\vct r),\\
 c&=(\{\vct0\},\vct y),&\mathcal W(\{\vct E_i\},\vct e)&=(\{\vct E_i\},w\vct e).
\end{align*}
The primal residual is $\mathcal Lu+\mathcal Mz-c$, measured in the norm induced by $\mathcal W$, and the dual residual is $\beta\mathcal L^*\mathcal W\mathcal M(z^{k+1}-z^k)$.
Both objective blocks are proper closed convex functions on real Hilbert spaces obtained from the complex pairings. The Toeplitz constraint is linear. Stack~\eqref{eq:split} and multiply its measurement equality by $\sqrt w$ to obtain standard two-block ADMM. A saddle point and positive fixed penalty imply objective, residual, and dual convergence~\cite{boyd2011admm,eckstein1992dr}. The primal constraint map contains every $\vct S_i$ and is injective in all moment variables. The copy map contains every $\vct Z_i$ and $\vct r$ and is also injective. The full-column-rank conditions for convergence of variable iterates are therefore satisfied. After finite adaptation, the remaining sequence is ordinary fixed-penalty ADMM from its current initialization.
\end{proof}

\section{Dual Bounds and Localization}
\label{app:dual-proofs}
\begin{proof}[Proof of Proposition~\ref{prop:multiplier-map}]
The unscaled multiplier of $\vct G\widetilde{\vct x}+\vct r-\vct y=0$ is $\bm\eta=\beta w\vct s$. Writing its pairing as $\Rea\ip{\bm\lambda}{\vct y-\vct G\widetilde{\vct x}-\vct r}$ yields $\bm\lambda=-\bm\eta$. Minimizing the Lagrangian over the residual ball contributes $-\eps\norm{\bm\lambda}_2$, and the atomic-norm conjugate gives the constraint in~\eqref{eq:dual}. Returning to $\vct x=\sqrt M\widetilde{\vct x}$ returns $\vct G$ to $\vct F$ and leaves the measurement multiplier unchanged.
\end{proof}

\begin{proof}[Multiplier map for~\eqref{eq:coefficient-admm}]
Set $\vct a=\bm\zeta^k-\vct u_{\mathrm a}^k$ and $\vct P_{\mathcal S}=\vct D_{\mathcal S}\vct D_{\mathcal S}^{\dagger}$. Orthogonal projection onto the dictionary range gives
\[
 \norm{\vct D_{\mathcal S}\bm\alpha-\vct y}_2^2
 =\norm{\vct D_{\mathcal S}\bm\alpha-\vct P_{\mathcal S}\vct y}_2^2+d_{\mathcal S}^2.
\]
This proves the feasibility condition in Section~\ref{sec:coefficient}. When $\eps>d_{\mathcal S}$, strict feasibility guarantees a finite multiplier for the projection subproblem
$\min_{\bm\alpha}\frac12\norm{\bm\alpha-\vct a}_2^2$ subject to $\bm\alpha\in\mathcal C_{\mathcal S}$. With residual orientation $\vct y-\vct D_{\mathcal S}\bm\alpha-\vct r$, stationarity gives $\bm\alpha-\vct a=\vct D_{\mathcal S}^H\bm\gamma$. In the feasible zero-radius case, the affine projection is
\[
 \bm\alpha=\vct a+\vct D_{\mathcal S}^{\dagger}(\vct y-\vct D_{\mathcal S}\vct a),
\]
and $\bm\gamma=(\vct D_{\mathcal S}^{\dagger})^H(\bm\alpha-\vct a)$ satisfies the same stationarity equation. At $\eps=d_{\mathcal S}>0$, the feasible residual is orthogonal to the dictionary range, so a finite residual-ball multiplier need not represent a nonzero projection correction. Under the stated multiplier-existence conditions, scaling the projection objective by $\beta$ gives $\bm\lambda=\beta\bm\gamma$. This map is distinct from~\eqref{eq:lambdamap} for the moment splitting.
\end{proof}

\begin{proof}[Proof of~\eqref{eq:contact}]
For a norm-attaining atomic decomposition, dual feasibility gives
\begin{equation*}
 \Rea\{c_\ell\overline{p_{i_\ell}(\theta_\ell)}\}\le |c_\ell|.
\end{equation*}
Primal-dual optimality forces equality after summing the terms, so each nonzero term attains equality. This gives~\eqref{eq:contact}.
\end{proof}

\begin{proof}[Proof of~\eqref{eq:enclosure}]
For $f=|p|^2$, $|f''|\le2(|p'|^2+|p||p''|)\le2(A_1^2+A_0A_2)$. At a global maximum $\theta_\star$, $f'(\theta_\star)=0$. A nearest node is within $h$; Taylor's inequality gives the claim.
\end{proof}

\begin{proof}[Proof of Proposition~\ref{prop:dual-enclosure}]
Let $B=\sup_{\theta\in\T}|p_i(\theta)|$. The case $B=0$ is immediate. At a maximizing angle $\theta_\star$, rotate $p_i$ by a unit scalar so that its real part $q$ satisfies $q(\theta_\star)=B$ and $q'(\theta_\star)=0$. Bernstein's inequality gives $\norm{q''}_\infty\le I^2\norm{q}_\infty\le I^2B$. A nearest FFT node is within $h$, so $b_g\ge B-I^2Bh^2/2$. Rearranging proves~\eqref{eq:bernstein-enclosure} when $I^2h^2<2$.
\end{proof}

\begin{proof}[Proof of Proposition~\ref{prop:dual-margin}]
Write $d\widehat\nu=\omega\,d|\widehat\nu|$, with $|\omega|=1$. Then
\begin{align*}
 \gamma|\widehat\nu|(E)&\le\int(1-\Rea\{\omega\overline p\})\,d|\widehat\nu|\\
 &=\norm{\widehat\nu}_{\mathrm{TV}}-
 \Rea\ip{\bm\lambda_{\mathrm f}}{\F_\nu\widehat\nu}\le U-d_{\mathrm{lb}}.
\end{align*}
The final step uses data feasibility and Cauchy-Schwarz with radius $\eps$.
\end{proof}

\section{Equal-Bearing DCR Representation}
\label{app:dcr-proof}
\begin{proof}[Proof of Proposition~\ref{prop:dcrcollapse}]
Equal bearings give $f_1=f_2$ in~\eqref{eq:dcradapt}. Factoring $\vct a_{\mathrm{ang}}(f_1)^T$ in~\eqref{eq:dcrlift} gives~\eqref{eq:dcrmerge}. The one-atom representation has cost $\norm{\vct u_1+\vct u_2}_2$, and the triangle inequality gives the second bound. Its standard moment construction has an angular block proportional to one Vandermonde outer product and hence rank at most one. If $\vct u_1+\vct u_2=0$, the zero moment matrix is admissible. This construction does not impose a rank condition on every optimizer of the relaxed problem.
\end{proof}

\begin{proof}[Proof of Proposition~\ref{prop:dcr-conditioning}]
A $J\times LP_{\mathrm{DCR}}$ matrix has full column rank only if $J\ge LP_{\mathrm{DCR}}$. For any unit $\vct u\in\C^{P_{\mathrm{DCR}}}$, test $\vct V_{\mathrm{DCR}}$ on $(\vct u^T,-\vct u^T)^T/\sqrt2$. The resulting norm is at most $\norm{\vct A}_2\norm{\vct G_{\mathrm{DCR}}}_2\max_n|e^{2\pi\mathrm i nf_1}-e^{2\pi\mathrm i nf_2}|/\sqrt2$. Periodicity and $|e^{\mathrm i t}-1|\le|t|$ bound the maximum by $2\pi(N-1)\delta_f$. Taking the infimum over all unit input vectors proves~\eqref{eq:dcr-conditioning}.
\end{proof}

\section{Feasible Bounds and the Reduced Jacobian}
\label{app:feasible-proofs}
\begin{proof}[Proof of~\eqref{eq:sparseupper}]
An extracted representation with original range bins gives $\widehat{\vct X}=\sum_\ell\widehat c_\ell\vct v_I(\widehat\theta_\ell)\vct e_{i_\ell}^T$. By the atomic-norm definition, $\norm{\widehat{\vct X}}_{\A}\le\sum|\widehat c_\ell|$. If it satisfies the original data ball, weak duality gives
\begin{equation}
 d_{\mathrm{lb}}\le v_\star\le\norm{\widehat{\vct X}}_{\A}\le\sum_\ell|\widehat c_\ell|.
\end{equation}
Global optimality of the local correction is unnecessary: its purpose is to construct a feasible upper bound, while the dual lower bound controls suboptimality independently. Continuously refined ranges need not belong to the original finite-grid atom set, so this bracket cannot automatically be applied to that different reconstruction.
\end{proof}

\begin{proof}[Proof of~\eqref{eq:supportbound}]
For any feasible $\vct b$ and $\bm\lambda_S$ with $\norm{\vct W_S^H\bm\lambda_S}_\infty\le1$,
\begin{align*}
 \Rea(\vct y^H\bm\lambda_S)-\eps\norm{\bm\lambda_S}_2
 &\le\Rea((\vct W_S\vct b)^H\bm\lambda_S)\\
 &\le\norm{\vct b}_1.
\end{align*}
Taking the infimum over feasible $\vct b$ proves the lower bound. If a feasible unrestricted representation has cost below $\ell_S$, then $v_\star< v_S$, which excludes an optimal representation supported on $S$.
\end{proof}

\begin{proof}[Justification of~\eqref{eq:repair}]
After Toeplitz projection of $\vct T_i$, the update in~\eqref{eq:repair} replaces the Hermitian block $\vct B_i$ by $\vct B_i+\delta_i\vct I_{M+1}\succeq0$. The upper-left block remains Toeplitz, and $\vct X$ is unchanged. The objective increases by $\delta_i/2+\delta_i/2=\delta_i$. The data constraint is therefore preserved whenever $\vct X$ was data feasible before the repair.
\end{proof}

\begin{proof}[Proof of~\eqref{eq:vprojJac}]
For~\eqref{eq:vprojJac}, differentiate $\vct W^H\vct z=0$ and $\vct z=\vct W\widehat{\vct c}-\vct y$ along a real angular perturbation. With $d\vct W=\vct w'_\ell\vct e_\ell^T d\theta_\ell$, solve
\begin{equation}
 \vct W^H\vct W\,d\widehat{\vct c}
 =-\vct W^H d\vct W\widehat{\vct c}-(d\vct W)^H\vct z.
\end{equation}
Substitution into $d\vct z=d\vct W\widehat{\vct c}+\vct Wd\widehat{\vct c}$ gives~\eqref{eq:vprojJac}, including its residual-dependent second term.
\end{proof}

\begin{proof}[Proofs of~\eqref{eq:beam} and~\eqref{eq:rate}]
For nonzero $\widehat{\vct h}$, orthogonal projection gives
\begin{equation*}
 \norm{\Pi_{\widehat{\vct h}}^\perp\vct h}_2
 \le\norm{\vct h-\widehat{\vct h}}_2.
\end{equation*}
The Pythagorean identity then yields~\eqref{eq:beam}, with the lower bound clipped at zero. Since $\log_2(1+\rho u)$ is increasing in $u\ge0$, substituting the beam-gain bound into the spectral-efficiency difference proves~\eqref{eq:rate}.
\end{proof}

\bibliographystyle{IEEEtran}
{\interlinepenalty=10000
\bibliography{references}}
\end{document}